\documentclass[aps,prl,twocolumn,superscriptaddress,amsmath,amssymb]{revtex4-2}
\usepackage{times}
\usepackage[unicode]{hyperref}
\usepackage{graphicx}
\begin{document}

\title{Radiative Neutron Capture on $^{16}$O from a Microscopic Self-Energy beyond the Mean Field}

\author{T.~Dieu~Thuy}
\affiliation{Faculty of Physics, University of Education, Hue University, 34 Le Loi Street, Hue City 52000, Vietnam}
\affiliation{Center for Theoretical and Computational Physics, University of Education, Hue University, 34 Le Loi Street, Hue City 52000, Vietnam}
\affiliation{Phu Xuan University, 28 Nguyen Tri Phuong Street, Hue City 52000, Vietnam}
\author{N.~Hoang~Tung}
\affiliation{Interdisciplinary Research Center for Industrial Nuclear Energy (IRC-INE), King Fahd University of Petroleum and Minerals, Dhahran, Saudi Arabia}
\author{N.~Hoang~Phuc}
\affiliation{Faculty of Applied Science, Ho Chi Minh City University of Technology, 268 Ly Thuong Kiet Street, Dien Hong Ward, Ho Chi Minh City, Vietnam}
\affiliation{Vietnam National University Ho Chi Minh City, Linh Xuan Ward, Ho Chi Minh City, Vietnam}
\author{T.~V.~Nhan~Hao}
\email{tvnhao@hueuni.edu.vn}
\affiliation{Faculty of Physics, University of Education, Hue University, 34 Le Loi Street, Hue City 52000, Vietnam}
\affiliation{Center for Theoretical and Computational Physics, University of Education, Hue University, 34 Le Loi Street, Hue City 52000, Vietnam}

\begin{abstract}
A microscopic self-energy beyond the mean field, without adjusted parameters, is applied to direct neutron capture. One particle-vibration coupling self-energy, computed on the radial mesh for six Skyrme interactions, gives the bound states and the $d_{3/2}$ resonance of $^{17}$O and the $^{16}$O$(n,\gamma)^{17}$O cross sections. The 30 keV Maxwellian-averaged cross section is 30.4--34.3 $\mu$b for three interactions, within the measured nonresonant $32.4\pm3.2$ $\mu$b. The $1d_{5/2}$ orbit is overbound by 0.9--1.6 MeV, as in an \textit{ab initio} self-energy, which explains the excess of its asymptotic normalization.
\end{abstract}

\maketitle

Neutron-capture cross sections are fundamental inputs for the synthesis of heavy elements in stars and are measured at white-neutron facilities such as GELINA, LANSCE, ANNRI, Back-n, and n\_TOF \cite{DomingoPardo2025,Lerendegui2026,Hu2026}. However, in light nuclei such as the Si isotopes, the small cross sections contain a significant direct-capture part, estimated theoretically or from the thermal value \cite{DomingoPardo2025}, and the short-lived nuclei of the intermediate and rapid neutron-capture processes are not accessible to neutron beams and targets \cite{Lerendegui2026}. The stellar rates then depend on a theory of direct capture, which should be free of adjusted parameters and tested where accurate data exist.

The $^{16}$O$(n,\gamma)^{17}$O reaction offers such a test: its cross section is only tens of microbarns at stellar energies, but the abundance of $^{16}$O makes it a neutron poison in the $s$ process of massive stars \cite{Igashira1995,Mohr2016}. The capture proceeds mainly by direct $p$-wave transitions to the $5/2^+$ ground state and the $1/2^+$ state at 0.87 MeV \cite{Mohr2016}, and the partial cross sections were measured at average laboratory energies $E_n=20$--280 keV \cite{Igashira1995} and 157--556 keV, across the $3/2^-$ resonance at $E_n=437$ keV \cite{Nagai2020}.

In potential models, the depth is fitted to the binding energies, and the spectroscopic factor is set to one \cite{Huang2010} or fitted to the capture data \cite{Mohr2016}. With the Skyrme Hartree-Fock (HF) field, a factor $\lambda_b=0.90$ is still needed for $1d_{5/2}$ \cite{LeAnh2021}. The dispersive optical model describes bound and scattering states with one potential fitted to data \cite{Mahzoon2014,Dickhoff2019,Bespalova2025} and was applied to the capture on $^{12}$C and $^{16}$O with the depth fitted to the binding energies \cite{Kitazawa1998,Kitazawa2002}. The relativistic mean field with resonant states gives the bound states and the $d_{3/2}$ resonance, but the capture uses Woods-Saxon fits to it with a spectroscopic factor of one \cite{Zhang2021}, and the \textit{ab initio} self-consistent Green's function gives the spectrum of $^{17}$O but not the capture \cite{Idini2019}. In the particle-vibration coupling (PVC), the nucleon couples to the random-phase approximation (RPA) phonons built with the same interaction as the mean field \cite{Bernard1980,Hao2015,Blanchon2015}. The self-energy is either a matrix in the HF basis of a finite box with the full Skyrme vertex \cite{Colo2010,Cao2014,Hao2015}, or a continuum Green's function with a Landau-Migdal vertex \cite{MizuyamaColo2012}, applied to $n+^{16}$O above 4 MeV only \cite{Mizuyama2012}, although, in a Landau-Migdal estimate, the velocity-dependent terms cancel 50--75\% of the velocity-independent part of the vertex \cite{Colo2010}. However, to our knowledge, a microscopic self-energy beyond the mean field has not been used for direct capture.

The goal of the present work is to compute the bound states, the low-energy resonance, and the capture of $n+^{16}$O from one PVC self-energy without adjusted parameters. The self-energy keeps the full Skyrme vertex and is built directly on the coordinate mesh, so that the external neutron has the correct asymptotic form.

\textit{Model.} Six interactions are used: SLy4 and SLy5 \cite{Chabanat1998}, SkM* \cite{Bartel1982}, SGII \cite{VanGiai1981}, LNS \cite{Cao2006}, and SIII \cite{Beiner1975}. The HF equations of $^{16}$O are solved in a box of 24 fm with a step of 0.1 fm. Natural-parity phonons $0^+$--$5^-$ below 50 MeV with at least 5\% of the isoscalar or isovector strength are kept \cite{Hao2015} (30 MeV in Refs.~\cite{Colo2010,Cao2014}). This cutoff is the only prescription, since the self-energy of a zero-range force diverges as the space is enlarged \cite{Cao2014}. The vertex contains all Skyrme terms except the tensor terms, which are omitted everywhere, and the $J^2$ terms are kept for SLy5 and LNS only, in the mean field, the RPA, and the vertex alike, so that the vertex equals the residual interaction that generates the phonons. The self-energy is $\Sigma=\Sigma^{\rm RPA}-\tfrac12\Sigma^{(2)}$, where $\Sigma^{(2)}$ removes the double counting of the second-order graphs \cite{Bernard1980,Hao2015}. The lowest intermediate configuration, a $1d_{5/2}$ neutron coupled to the $3^-_1$ phonon (6.1--7.7 MeV), lies at 1.6--3.7 MeV. Below it the phonons are excited only virtually, and $\Sigma$ is real but not zero. The propagators contain a width of 6.25 keV, and the imaginary part that it generates is removed for phonons above the neutron energy. The intermediate particle states use the reduced mass $\mu$ of the neutron. At negative and positive energies, the neutron obeys \cite{Bernard1980,Dickhoff2019}
\begin{equation}
(h_\mathrm{HF}-E)\,\psi(\mathbf r)+\!\int\!d\mathbf r'\,\Sigma(\mathbf r,\mathbf r';E)\,\psi(\mathbf r')=0,
\label{eq:dyson}
\end{equation}
where $h_\mathrm{HF}$ is the Skyrme HF Hamiltonian with the reduced mass $\mu$ in the kinetic energy. It contains a central and a spin-orbit potential, and its nonlocality reduces to a position-dependent effective mass $m^*(r)$ \cite{Bernard1980}. The substitution $u_{lj}=h\phi_{lj}$ with $h(r)=[m^*(r)/m]^{1/2}$ gives an equivalent local potential \cite{DoverVanGiai1972}, and $\Sigma$ enters as $h(r)\,r\,\Sigma_{lj}(r,r';E)\,r'h(r')$. The radial equation is solved on a Lagrange mesh of 240 points with a channel radius $a=24$ fm \cite{Descouvemont2010}. For a bound state, the eigenvalue $e(E)$ of Eq.~(\ref{eq:dyson}), with $\Sigma$ fixed at the energy $E$, satisfies $e(E)=E$, and $Z=(1-\partial e/\partial E)^{-1}$. The squared asymptotic normalization coefficient (ANC) is $C^2=Zb^2$, with $b$ obtained from the Whittaker function at $r=a$. Resonances are located at $\delta=\pi/2$, and their width is $\Gamma=2(d\delta/dE)^{-1}$ \cite{LeAnh2026}. The E1 capture uses the effective charge $-8/17$ and the calculated photon energies.

\textit{Self-energy on the mesh.} Because the Skyrme force has zero range, the external neutron enters each vertex linearly, through $u(r)$ and $u'(r)$ at the same point. A vertex computed with a unit vector on the mesh, $u(r_i)=\delta_{ik}$, is therefore the kernel of the vertex at $r_k$, and the sum over intermediate states and phonons gives $\Sigma_{lj}(r_k,r_{k'};E)$ on all $240\times240$ points without any expansion. Applied to the HF states, this kernel reproduces the vertices of the basis calculation within $5\times10^{-15}$ of their maximum. When $a$ is reduced from 24 to 12 fm at the same mesh density, the energies change by less than 10 eV and the Maxwellian-averaged cross section (MACS) by 0.03\%.

\begin{figure}[tb]
\includegraphics[width=\columnwidth]{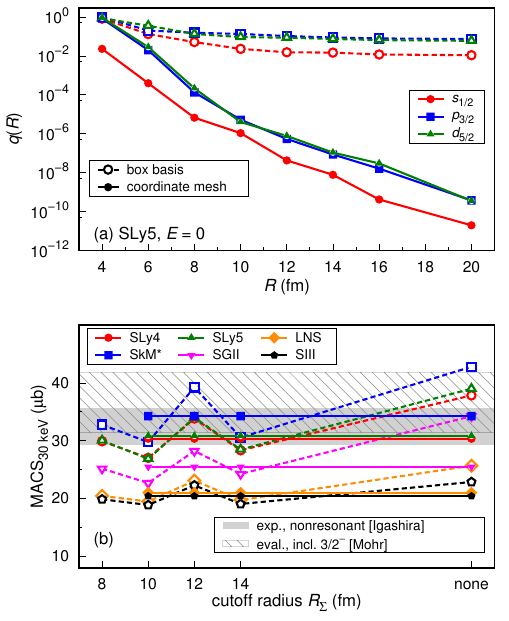}
\caption{(a) Range of the self-energy, $q(R)$: largest $|\Sigma_{lj}(r,r';E=0)|$ with $r\ge R$ or $r'\ge R$, relative to its maximum (SLy5). Open symbols: box-basis expansion; filled symbols: mesh kernel. (b) MACS at 30 keV (direct capture to $5/2^+$ and $1/2^+$) with $\Sigma(r,r')=0$ beyond $R_\Sigma$. Gray band: nonresonant value \cite{Igashira1995}; hatched band: evaluation including the $3/2^-$ resonance \cite{Mohr2016}.}
\label{fig:kernel}
\end{figure}

The basis calculation uses instead $\sum_{ab}u_a(r)\Sigma_{ab}u_b(r')$ \cite{Hao2015}, here over the 8--9 box states of each partial wave, and this projection is not short ranged. Beyond 10 fm, the mesh kernel is below $10^{-5}$ of its maximum, as expected from vertices that contain the phonon transition densities, whereas the box-basis kernel is still 1--7\% at 20 fm [Fig.~\ref{fig:kernel}(a)], because the truncated sum $\sum_au_a(r)u_a(x)$ decreases only as $1/|r-x|$. For $1d_{5/2}$ in SLy5, $C^2$ is $7.2\times10^4$ fm$^{-1}$ in the box basis and 2.00 fm$^{-1}$ on the mesh. When $\Sigma(r,r')$ is set to zero beyond $R_\Sigma$, the MACS at 30 keV varies by up to 51\% in the box basis and by less than $10^{-4}$ on the mesh [Fig.~\ref{fig:kernel}(b)]. The tails matter for bound states and for the partial waves suppressed by the centrifugal barrier, where the true wave function is small, whereas the box-basis kernel places the $d_{3/2}$ resonance within 14 keV of the mesh result.

\begin{table}[tb]
\caption{Results with the PVC self-energy on the mesh: c.m. energies (MeV), $C^2$ (fm$^{-1}$), $d_{3/2}$ resonance (MeV/keV), $\chi^2=\sum_i[(\sigma^{\rm th}_i-\sigma^{\rm exp}_i)/\Delta\sigma^{\rm exp}_i]^2$ for the eight partial cross sections at $E_n=20$--157 keV \cite{Igashira1995,Nagai2020} (HF in parentheses), and MACS at 30 keV ($\mu$b).}
\label{tab:main}
\begin{ruledtabular}
\begin{tabular}{lccccccc}
Force & $\varepsilon_{5/2^+}$ & $\varepsilon_{1/2^+}$ & $C^2_{5/2^+}$ & $C^2_{1/2^+}$ & $E_R$/$\Gamma$ & $\chi^2$ & MACS \\
\hline
SLy4 & $-5.52$ & $-3.60$ & 1.92 & 10.17 & 0.68/60 & 21 (40) & 30.4 \\
SkM* & $-5.74$ & $-3.65$ & 2.11 & 10.10 & 0.57/42 & 50 (35) & 34.3 \\
SLy5 & $-5.61$ & $-3.57$ & 2.00 & 9.99 & 0.67/60 & 24 (40) & 30.9 \\
SGII & $-5.47$ & $-3.29$ & 1.62 & 7.90 & 0.64/50 & 14 (52) & 25.5 \\
LNS  & $-5.06$ & $-3.14$ & 1.06 & 6.59 & 1.15/165 & 25 (71) & 21.1 \\
SIII & $-5.63$ & $-2.42$ & 1.65 & 4.63 & 1.59/356 & 28 (73) & 20.5 \\
\end{tabular}
\end{ruledtabular}
\end{table}

\begin{table*}[tb]
\caption{Comparison with experiment and with other approaches: c.m. energies (MeV), $d_{3/2}$ resonance (MeV/keV), $C^2$ (fm$^{-1}$), and MACS at 30 keV ($\mu$b). Present work: lowest and highest values over the six interactions. Experimental energies ($E_x-S_n$, $S_n=4.143$ MeV) and width from Ref.~\cite{Tilley1993}; ``Input'': taken from experiment.}
\label{tab:methods}
\begin{ruledtabular}
\begin{tabular}{llccccccc}
Approach & Adjusted & $\varepsilon_{5/2^+}$ & $\varepsilon_{1/2^+}$ & $E_R$ & $\Gamma$ & $C^2_{5/2^+}$ & $C^2_{1/2^+}$ & MACS \\
\hline
Experiment & & $-4.14$ & $-3.27$ & 0.94 & 96 & $0.69(3)$\footnotemark[1] & \begin{tabular}[t]{@{}c@{}}$5.0(13)$\footnotemark[2]\\ $11.2(9)$\footnotemark[3]\end{tabular} & $32.4(32)$\footnotemark[4] \\
HF, this work & none & $-3.75$, $-4.52$ & $-1.16$, $-2.34$ & 1.71, 2.57 & 442, 1039 & 0.42, 0.92 & 1.7, 4.8 & \\
PVC, this work & none & $-5.06$, $-5.74$ & $-2.42$, $-3.65$ & 0.57, 1.59 & 42, 356 & 1.06, 2.11 & 4.6, 10.2 & 20.5, 34.3 \\
\textit{Ab initio} SCGF \cite{Idini2019} & none & $-5.06$ & $-3.58$ & 0.91 & & & & \\
RMF+ACCC+BCS \cite{Zhang2021} & none\footnotemark[6] & $-4.42$, $-5.23$ & & 0.36, 1.04 & 7, 112 & & & \\
Gamow shell model \cite{Okolowicz2012} & thresholds & input & input & & & 0.65 & 7.8 & \\
Dispersive opt. model \cite{Bespalova2025} & depth, $a_\mathrm{HF}$ & input & input & & & 0.73 & 9.1 & \\
Potential, $S=1$ \cite{Huang2010} & depth & input & input & & & 0.81 & 9.1 & \\
Potential, fitted $S$ \cite{Mohr2016} & depth, $S$, $\Gamma_\gamma$ & input & input & & & & & $34.9^{+7.0}_{-3.5}$\footnotemark[5] \\
\end{tabular}
\end{ruledtabular}
\footnotetext[1]{$C^2=2\kappa\bar{C}^2$, with the recommended $\bar{C}^2=0.79(4)$ of Ref.~\cite{Burzynski1983}.}
\footnotetext[2]{Elastic phase shifts \cite{Blokhintsev2019}.}
\footnotetext[3]{$^{16}$O$(d,p)$ transfer, continued to the pole \cite{BlokhintsevSavin2024}.}
\footnotetext[4]{Nonresonant, Eq.~(4) of Ref.~\cite{Igashira1995}.}
\footnotetext[5]{Recommended value, including the $3/2^-$ resonance.}
\footnotetext[6]{Four relativistic interactions; the capture uses Woods-Saxon fits with $S=1$.}
\end{table*}

\textit{Single-particle states.} The coupling lowers the three states by 1.0--1.6 MeV (Tables~\ref{tab:main} and \ref{tab:methods}). With phonons at 6 MeV and above, the states are shifted without fragmentation, with $Z=0.93$--0.98 for $1d_{5/2}$ and 0.92--0.94 for $2s_{1/2}$. For five interactions, the $2s_{1/2}$ state lies at $-3.14$ to $-3.65$ MeV (experiment $-3.27$ MeV \cite{Tilley1993}), and for four of them the $d_{3/2}$ resonance moves from 1.7--1.9 MeV to 0.57--0.68 MeV, with a width of 42--60 keV (experiment 0.94 MeV, 96 keV). Over the HF and PVC results, the width scales as $E_R^{2.2}$, as expected behind the $d$-wave barrier, and this gives about 120 keV at the experimental energy. The $1d_{5/2}$ state, within 0.4 MeV of experiment in HF, is overbound by 0.9--1.6 MeV. The $N=8$ gap is already 0.6--2.5 MeV too small in HF and is reduced by a further 1.2--1.8 MeV. The $N=20$ gap of $^{40}$Ca is also too small in HF \cite{Colo2010,Cao2014}, and a refit at the PVC level was proposed \cite{Cao2014,MizuyamaColo2012}. The \textit{ab initio} self-energy also overbinds $1d_{5/2}$, by 0.92 MeV, and gives the $d_{3/2}$ resonance at 0.91 MeV \cite{Idini2019}, while the relativistic mean field overbinds $1d_{5/2}$ by 0.3--1.1 MeV \cite{Zhang2021}.

For $2s_{1/2}$, $C^2$ rises from 1.7--4.8 fm$^{-1}$ in HF to 4.6--10.2 fm$^{-1}$, within the empirical values, which differ by a factor of two (Table~\ref{tab:methods}). For $1d_{5/2}$, $C^2$ is 0.42--0.92 fm$^{-1}$ in HF, close to the empirical $0.69\pm0.03$ fm$^{-1}$ \cite{Burzynski1983} and to the models fitted to the binding energy \cite{Okolowicz2012,Bespalova2025,Huang2010}, and the coupling raises it to 1.06--2.11 fm$^{-1}$. This excess follows from the overbinding: outside the nucleus, the orbit decays as $e^{-\kappa r}$ with $\kappa\propto|\varepsilon|^{1/2}$, so that an amplitude fixed at the surface corresponds to an ANC that grows exponentially with $\kappa$. The twelve HF and PVC values fall on one line of $\ln C^2$ versus $\kappa$ (rms deviation 11\%). At the experimental binding energy, which lies within the range of the HF values, this line gives 0.66 fm$^{-1}$ (0.59--0.74), in agreement with experiment.

\begin{figure}[tb]
\centering
\includegraphics[width=0.76\columnwidth]{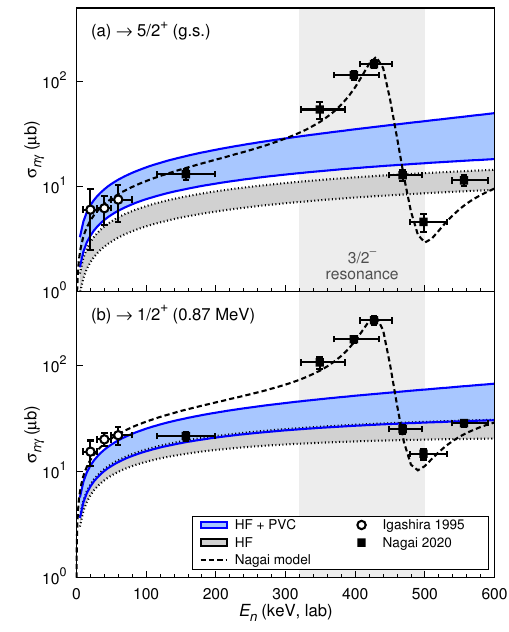}
\caption{Partial capture cross sections to the $5/2^+$ (a) and $1/2^+$ (b) states. Bands: range over the interactions (PVC and HF). Data (bars: energy bins): Table~1 of Ref.~\cite{Igashira1995} (circles; the 280 keV point, $\pm$55--100\%, not shown) and Table~IV of Ref.~\cite{Nagai2020} (squares). Dashed line: direct capture interfering with a $3/2^-$ Breit-Wigner resonance, digitized from Fig.~7 of Ref.~\cite{Nagai2020}. Shaded: $3/2^-$ resonance region, absent from the present $p_{3/2}$ wave.}
\label{fig:capture}
\end{figure}

\textit{Capture.} In Fig.~\ref{fig:capture}, we show the partial cross sections. The $d_{3/2}$ resonance has positive parity and does not enter the E1 capture. The E1 capture to $5/2^+$ proceeds from the incoming $p_{3/2}$ wave, and the capture to $1/2^+$ from both $p_{1/2}$ and $p_{3/2}$. In the MACS at 30 keV, the $f$ waves give less than $2\times10^{-4}$ of the $5/2^+$ part, and the $p_{3/2}$ wave gives 69--75\% of the $1/2^+$ part and 80--84\% of the total. For the eight points at 20--157 keV, where direct capture dominates \cite{Nagai2020} (the resonance gives 4--6\% at 20--60 keV \cite{Igashira1995}), $\chi^2$ decreases from 40--73 in HF to 14--28 with the coupling for five interactions and increases from 35 to 50 for SkM*. The MACS at 30 keV is 30.4--34.3 $\mu$b for SLy4, SLy5, and SkM*, within the nonresonant value of $32.4\pm3.2$ $\mu$b \cite{Igashira1995}, and 20.5--25.5 $\mu$b for SGII, LNS, and SIII, which bind $2s_{1/2}$ more weakly. The calculated $p_{3/2}$ wave has no resonance at these energies. Below 2.4 MeV, a $p_{3/2}$ resonance appears only for SkM*, at 1.11 MeV with $\Gamma=213$ keV, and the poles of $\Sigma$ lie at 1.6 MeV and above. The capture is therefore compared with the nonresonant value, which assumes that the resonance can be separated from the direct capture, although both proceed through the same $p_{3/2}$ wave and interfere. The recommended value, $34.9^{+7.0}_{-3.5}$ $\mu$b, also contains the $3/2^-$ resonance and its interference with direct capture \cite{Mohr2016}.

At 157 keV, the PVC bound state raises the ground-state capture by a factor of 1.49--1.59, and the PVC incoming wave adds a factor of 1.17--1.63. The first factor hides a cancellation: the photon phase space ($\propto E_\gamma^3$) alone gives 2.0--2.7 for the $5/2^+$ state and 3.6--7.6 for the $1/2^+$ state, whereas the squared dipole matrix element falls to 0.58--0.74 and 0.16--0.34 of its HF value, although $C^2$ more than doubles. For a capture far outside the nucleus, the more bound orbit has the smaller amplitude despite its larger ANC, so that the cross section depends on the binding energy much more weakly than the ANC. Part of the agreement nevertheless comes from the overbinding of $1d_{5/2}$ through the photon energy: with the experimental photon energies, $\chi^2$ rises to 39--48 for four interactions and to 171 for SIII, and falls to 34 for SkM*.

The $3/2^-$ resonance ($E_R=0.411$ MeV c.m., $\Gamma=40$ keV \cite{Tilley1993,Nagai2020}) is not reproduced without adjustment by any calculation cited here. The potential models add a Breit-Wigner term \cite{Nagai2020,Mohr2016}, while the relativistic mean field and the \textit{ab initio} self-energy bind the $3/2^-$ state at $-0.5$ to $-1.0$ MeV \cite{Zhang2021} and $-2.24$ MeV \cite{Idini2019}. In the PVC, it can only be a doorway made of an $sd$ neutron and a negative-parity phonon, at $\varepsilon(1d_{5/2})+\omega(3^-_1)=1.6$--3.7 MeV, and its two $sd$ neutrons call for particle-particle phonons together with the particle-hole ones \cite{Barbieri2001}. A self-energy that generates the resonance would give the whole $p_{3/2}$ capture and must replace the present $p_{3/2}$ contribution, not be added to it, to avoid counting the direct part twice.

\textit{Conclusions.} We have computed the bound states, the $d_{3/2}$ resonance, and the capture of $n+^{16}$O from one PVC self-energy for six Skyrme interactions without adjustable parameters. The MACS at 30 keV is 20.5--34.3 $\mu$b, and three interactions fall within the nonresonant $32.4\pm3.2$ $\mu$b. Since the self-energy is built on the coordinate mesh, the results do not depend on a cutoff of its range or on the channel radius. The main deficiency is the $1d_{5/2}$ orbit, overbound by 0.9--1.6 MeV as in earlier PVC and \textit{ab initio} work. In the near future, we will compute the missing $3/2^-$ resonance, and its interference with direct capture in the same wave, by coupling the neutron also to the particle-particle phonons of $^{16}$O \cite{Barbieri2001}.

\begin{acknowledgments}
This work was supported by Hue University under the Core Research Program, Grant No. NCTB.DHH.2025.17. T. V. Nhan Hao also acknowledges the support from Vietnam Ministry of Education and Training (MOET) under Grant No. B2027-DHH-14.
\end{acknowledgments}

\bibliographystyle{apsrev4-2}
\bibliography{o16_ngamma_prl_v20}

\end{document}